# Energy–spatial encoding and reconstruction of BNCT neutron beams using moderated neutrons in borated polyethylene

C.Z. Wang,[1] Z.Y. Liu,[1] J.Z. Zhu,[1] Z.M. Hu,[1,2,*] X.C. Ma,[3] X.J. Zhou,[4] P.Q. Wang,[5] M. Nocente,[6] G. Croci,[6] D.Y. Shu,[3] P. Gong,[1,2] J.R. Zhou,[4] H. Zhang,[5] G. Gorini,[6] T.S. Fan,[7] and X.B. Tang,[1,2]

[1] *Department of Nuclear Science and Technology, Nanjing University of Aeronautics and Astronautics, Nanjing 210016, China*
[2] *Key Laboratory of Advanced Nuclear Technology and Radiation Protection, Ministry of Industry and Information Technology, Nanjing University of Aeronautics and Astronautics, Nanjing, 211106, China*
[3] *Neuboron Therapy System Ltd., Xiamen, 361000, China*
[4] *China Spallation Neutron Source, Dongguan, 523803, China*
[5] *National Institute of Metrology, Beijing 100029, China*
[6] *Department of Physics, University of Milan-Bicocca, Milan, 20126, Italy*
[7] *School of Physics, Peking University, Beijing 100871, China*

In accelerator-based boron neutron capture therapy (AB-BNCT), the energy and spatial distributions of neutron beams are key parameters for beam characterization and monitoring to ensure beam quality. This work proposes an approach to encode and reconstruct the energy–spatial distribution of BNCT beam profile from the spatial distribution of moderated neutrons within a moderator, with high spatial and energy resolutions. For localized normal incidence of epithermal neutrons on the moderator surface, incorporating $B_4C$ into polyethylene enhances the absorption of lower-energy neutrons scattered at larger angles. Consequently, the moderated neutron distribution within the moderator changes from a nearly spherical distribution with a diameter of ~7 cm into a narrow (sub-centimeter) and elongated (several-centimeter) shape, substantially improving spatial resolution. Meanwhile, detector elements at different depths exhibit distinct response functions with energy-dependent thresholds in the epithermal range, providing high energy resolution. A weight function was then developed to establish a mathematical relationship between the incident neutron beam distribution and the moderated neutron distribution, enabling reconstruction of the former from the latter. The resulting two-dimensional weight function exhibits sharp localization in both energy and spatial dimensions. Furthermore, a multi-parameter Tikhonov regularization method was developed for energy–spatial unfolding, achieving a relative deviation of only 0.9% in the reconstructed total fluence across eight concentric regions with sub-centimeter radial resolution. This study presents a framework for high-resolution energy–spatial encoding and reconstruction of BNCT neutron beams.

## I. INTRODUCTION.

Accelerator-based boron neutron capture therapy (AB-BNCT) is widely considered as a key technology for ushering in a new era of hospital-based BNCT facilities [1-4]. In an AB-BNCT facility, a high-current proton beam strikes a lithium or beryllium target to generate energetic neutrons which are further moderated, filtered, and collimated by a beam shaping assembly to form a therapeutic beam predominantly composed of epithermal neutrons. The energy and spatial distributions of the neutron beam provide the basis for accurate dose calculations in treatment planning systems [5-11]. However, Monte Carlo simulations may not always provide reliable predictions, owing to the challenges associated with accurately modeling the complex geometries and material properties of the numerous components in a beam shaping assembly [5-8]. Furthermore, high-current proton beams may experience transport instabilities arising from space-charge effects, while prolonged proton irradiation can induce thermal damage and blistering in solid targets, potentially altering the resulting neutron beam distributions [8,9,11]. Therefore, experimental measurements of the energy and spatial distributions of BNCT neutron beams are essential for beam characterization and monitoring, ultimately supporting beam quality assurance [5,6,10].

Achieving the measurements of BNCT neutron beams under intense neutron irradiation conditions remain particularly challenging. BNCT neutron beams typically have a circular cross section with a diameter on the order of 10 cm, with flux exceeding $10^9$ $cm^{-2} \cdot s^{-1}$. The neutron spectrum has a broad energy range, from approximately eV to MeV, with a dominant contribution in the keV epithermal region. What’s more, the neutron beam profile is not spatially uniform, with both the neutron spectrum and flux varying as a function of radial position [10,12]. Moderation type neutron spectrometers are widely used for measuring the neutron spectra of BNCT neutron beams [12-18]. These instruments primarily exploit the strong correlation between incident neutron energy and the counts of thermal neutron detectors at different moderation depths, as the response function of each detector depends strongly on its depth within the moderator. Multi-sphere spectrometers are typical utilization of this mechanism [13,14]. It typically comprises approximately ten spherical neutron counters that must be irradiated individually and sequentially to complete a measurement. Moreover, the different sphere diameters make it difficult to define the effective measurement volume and spatial boundaries within the BNCT beam profile. More specialized spectrometers have been developed to improve measurement efficiency or achieve a more compact design. Examples include a single cylindrical moderator containing several thermal neutron detectors arranged along its central axis [15,16] and a spectrometer employing a single thermal neutron detector with an adjustable moderator thickness [17,18]. However, the cross-sectional dimensions of these single-moderator spectrometers are comparable to those of the BNCT beam profile, limiting their ability to achieve high spatial resolution in neutron spectrum measurements at different radial positions. Multi-activation foil spectrometers are compact neutron measurement systems that use imaging plates to measure the radioactivity induced in activation foils after neutron irradiation [10,19-21]. Although this technique enables high-spatial-resolution measurements of neutron spectra at different radial positions, its implementation for efficient online monitoring and pre-treatment assessment of BNCT beam conditions remains challenging.

*Contact author: huzhm21@nuaa.edu.cn

When a radiation field interacts with a medium, the distributions of incident radiation parameters are mapped onto spatial distributions of measurable quantities within the medium through radiation transport processes [22-26]. For a given neutron field, the spatial distribution of moderated neutrons within the moderator is determined by the distributions of the incident neutron parameters, including energy, direction, and position [22-26]. For example, Hoshor et al. developed a neuron monitor capable of identifying both the direction and type of isotopic neutron sources, including the bare and shielded $^{252}Cf$, $^{241}AmBe$, and BePu sources [25,26]. In their work, the monitor consists of a cylindrical polyethylene moderator with a diameter of 15.2 cm and a length of 30.5 cm. Inserted inside the moderator are 64 pieces of $2 \times 2$ $cm^2$ Si-based thermal neutron detectors for charactering the spatial distribution of moderated neutrons inside the moderator. Therefore, in addition to providing information on incident neutron energies, the spatial distribution of moderated neutrons within the moderator can also provide information about the directions of the incident neutrons.

For incident epithermal neutrons, which constitute the main component of BNCT neutron beams, those scattered at larger angles generally undergo greater energy loss and are therefore more likely absorbed by $^{10}B$ when $B_4C$ is incorporated into a polyethylene moderator. This preferential absorption markedly suppresses the transverse spread of moderated neutrons within the moderator. As shown in Fig. 2, when 1 keV epithermal neutrons are incident at a point on the front surface of the borated polyethylene moderator, the moderated neutrons have a narrow and elongated distribution, which can retain direction of the incident neutrons. As BNCT neutron beams typically have a circular cross section with a diameter on the order of 10 cm, this finding suggests that the narrow, elongated distribution of moderated neutrons can be used to obtain the spatial profile of neutron beam with high spatial resolution. Furthermore, as gained experience from neutron spectrometers based on boron-doped materials, compact thermal neutron detectors placed at different depths exhibit narrow response functions, with thresholds increasing with incident neutron energy in the epithermal range [16-18], as shown in Fig. 5 in this study. This indicates that the depth-dependent distribution of moderated neutrons can distinguish incident neutrons with high energy resolution. Therefore, a neutron monitor incorporating an appropriately designed borated polyethylene moderator can reconstruct the energy and spatial distributions of BNCT neutron beams with high resolution by using the spatial distribution of moderated neutrons within the moderator.

In this work, we propose an energy–spatial response encoding of BNCT neutron beams using highly thermal neutron-absorbing moderator. The aim is to reconstruct the energy and spatial distributions of the neutron beam by using the spatial distribution of moderated neutrons within the moderator. MCNP simulations are used to compare PE, 25 wt.%$B_4C$/PE, and 50 wt.%$B_4C$/PE in terms of transverse response broadening and depth-dependent response functions, providing the basis for moderator material selection. A weight-function is introduced to establish a mathematical relationship between the two-dimensional distribution of incident neutrons and the spatial distribution of moderated neutrons within the moderator. Finally, several Tikhonov regularization methods were developed to test the energy–spatial unfolding of BNCT neutron beams.

## II. METHODOLOGY OF THE MONITOR

The borated polyethylene moderator is the main component of the monitor and plays a key role in determining its energy and spatial resolution. In this study, neutron transport simulations were performed using MCNP6.1.0 with neutron cross-section data from the ENDF/B-VII.1 library [27,28]. The $S(\alpha,\beta)$ thermal scattering treatment was applied to neutron transport in polyethylene for neutron energies below 0.4 eV [29].

In the simulation, the moderator was modeled as a cube with a side length of 10 cm, as shown in Fig. 1. The moderator materials considered were pure polyethylene (PE), 20 wt.% B/PE, and 40 wt.% B/PE, where the percentages represent the mass fractions of boron in the $B_4C$–PE mixtures. Neutrons were incident normally on the center of the moderator surface along the z-axis. The whole geometry of the moderator was divided into small voxels with dimensions of $0.1 \times 0.1 \times 0.1$ $cm^3$ using FMESH tally. At each voxel, the moderated neutron spectrum, expressed in terms of neutron fluence, was obtained over an energy range from $10^{-9}$ MeV to 10 MeV, divided into 100 logarithmically equally spaced energy groups. This allowed the energy spectra of moderated neutrons at different positions within the moderator to be obtained.

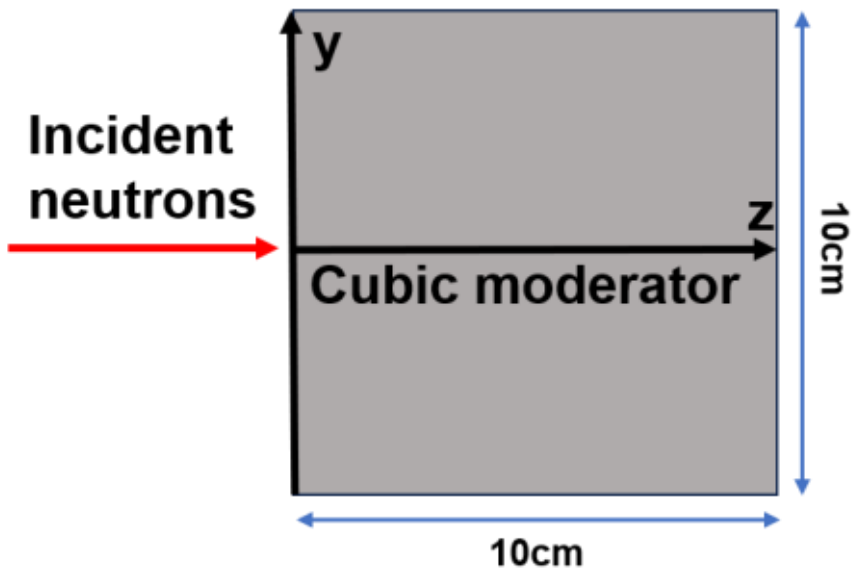

FIG. 1. Schematic diagram of the cubic moderator modeled in MCNP.

## A. Spatial distribution of moderated neutrons within the moderator

Fig. 2 shows the spatial distributions of moderated neutrons within a moderator made from pure PE, 20 wt.% B/PE, and 40 wt.% B/PE for 1 keV incident neutrons. In practice, moderated neutrons are typically measured using thermal neutron detectors coated with a neutron converter whose reaction cross section follows a $1/v$ energy dependence. Therefore, the spatial distribution is expressed in terms of the detector response at each voxel, defined as the expected detector count per unit incident neutron fluence. As an example, a GEM-based thermal neutron detector with a $B_4C$ converter coating on the cathode was used in this work to measure the spatial distribution of moderated neutrons [30]. The detailed calculation is given in Section III.

As shown in Fig. 2(a), 1 keV epithermal neutrons incident at a point on the front surface of the PE moderator produce a broad distribution of moderated neutrons, extending approximately 8 cm in the transverse (y) direction and 6 cm in the longitudinal (z) direction. The transverse broadening of moderated neutrons indicates that a PE-based monitor has limited spatial resolution, when inferring the incident neutron position at the front surface from the spatial distribution of moderated neutrons within the moderator. As shown in Figs. 2(b) and 2(c), introducing $B_4C$ into the PE moderator transforms the spatial distribution of moderated neutrons from a broadly spreading pattern around the incident point into a narrow, elongated one, with transverse and longitudinal widths of less than 1 cm and approximately 3 cm, respectively. Figs. 2(d–f) further illustrate that the transverse distributions of moderated neutrons in the 20 wt.% and 40 wt.% B/PE moderators exhibit a much more rapid decrease in magnitude with increasing transverse distance than that in the pure PE moderator. These results qualitatively demonstrate that introducing $B_4C$ into PE produces a narrow, elongated distribution of moderated neutrons, extending along the incident neutron direction. This characteristic is expected to improve the spatial

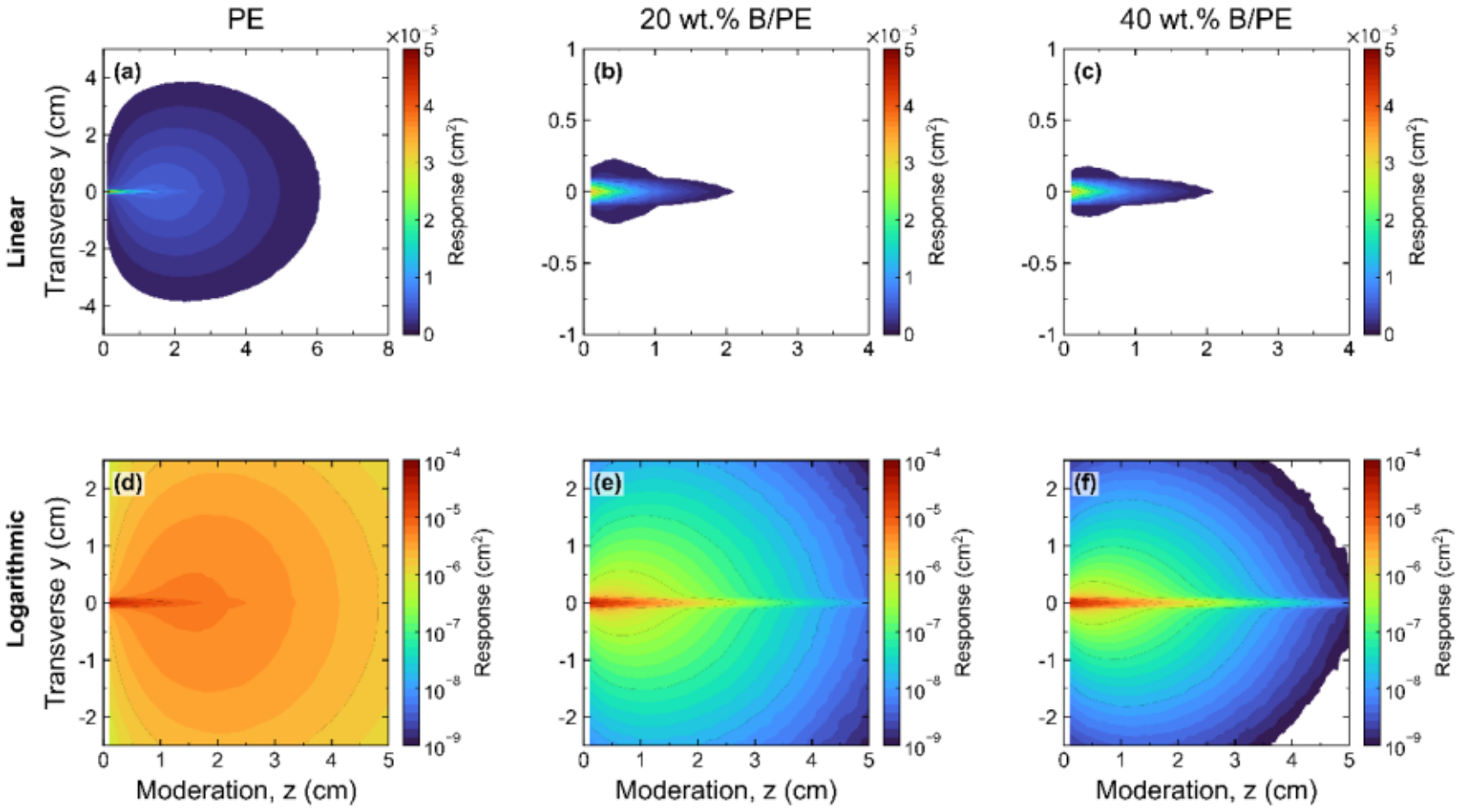

FIG. 2. Spatial distributions of moderated neutrons in borated polyethylene moderators with different boron contents for 1 keV neutrons incident along the z-axis: panels (a)–(c), linear scale; panels (d)–(f), logarithmic scale.

resolution of neutron beam monitors based on $B_4C$-doped polyethylene moderators.

Fig. 3 shows the transverse spatial distribution at different moderator depths for 1 keV neutrons incident at a point on the front surface of the PE moderator. The sharp peak highlighted in red represents the contribution of uncollided neutrons within the moderator. In contrast, scattered neutrons generally lose energy and undergo changes in propagation direction during moderation, resulting in transverse spatial spreading. The relative contribution of uncollided neutrons decreases with increasing moderation depth, whereas that of scattered neutrons increases. The total transverse distribution gradually evolves from a sharp peak toward an approximately Gaussian profile.

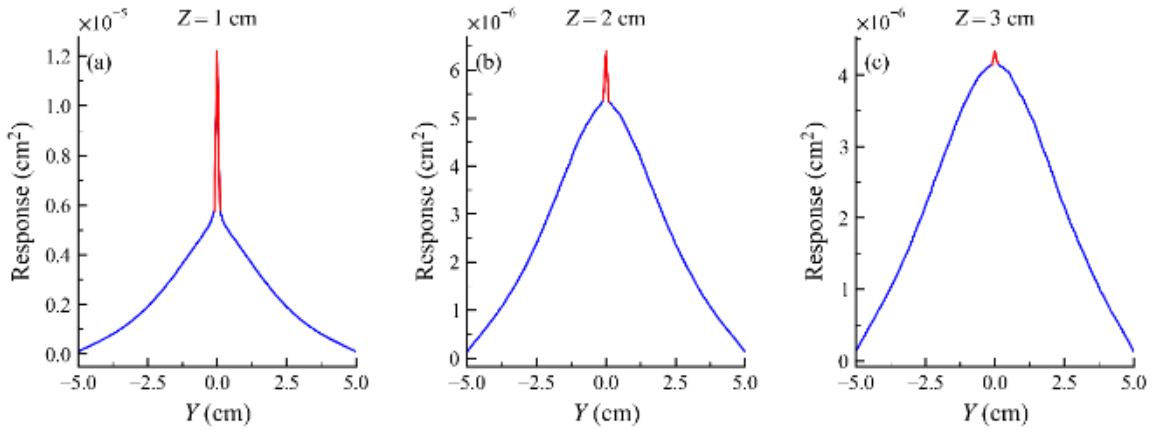

Fig. 3. Transverse distribution of moderated neutrons in the PE moderator for 1 keV neutrons incident along the z-axis. The red and blue curves represent the uncollided and scattered neutron components, respectively.

Uncollided neutrons retain their initial energies and propagation directions, undergoing no transverse deflection and thus forming an extremely narrow spatial distribution along the incident direction within the moderator. Therefore, the uncollided neutron fraction therefore provides a qualitative indication of incident neutron position. Their transverse distribution of scattered neutrons characterizes the degree of spatial broadening perpendicular to the incident direction during moderation and transport. In this study, this transverse broadening is quantified using the full width at half maximum (FWHM) of the transverse response distribution of scattered neutrons. A smaller FWHM indicates a less transverse broadening during moderation and transport, which favors improved spatial resolution.

Fig. 4 compares the spatial distribution patterns of moderated neutrons in the three moderator materials at different incident neutron energies. Panels (a)–(c) show the response fractions of uncollided neutrons as a function of moderation depth for the PE, 20 wt.% B/PE, and 40 wt.% B/PE moderators, respectively. Panels (d)–(f) show the corresponding variations in the FWHM of the transverse distributions of scattered neutrons with moderation depth. This fraction is defined as the ratio of the response contributed by uncollided neutrons to the total response at the same moderation depth.

As shown in Figs. 4 (a-c), for each moderator, lower incident energy neutrons generally have higher uncollided response fractions in each depth of moderator. For PE moderator, only very low energy neutrons (<100 eV) have fractions larger than 50%, indicating that the existence of thin PE moderator alters little the state of these low energy incident neutrons. In contrast, neutrons with energies above 100 eV undergo multiple collisions in the moderator before being detected, where the detection relies primarily on the scattered neutron component. The BNCT neutron beam dominates in the keV-range epithermal region, therefore, the spatial resolution is mainly determined by the scatted neutrons within PE moderator. As shown in Fig. 4(d), the transverse

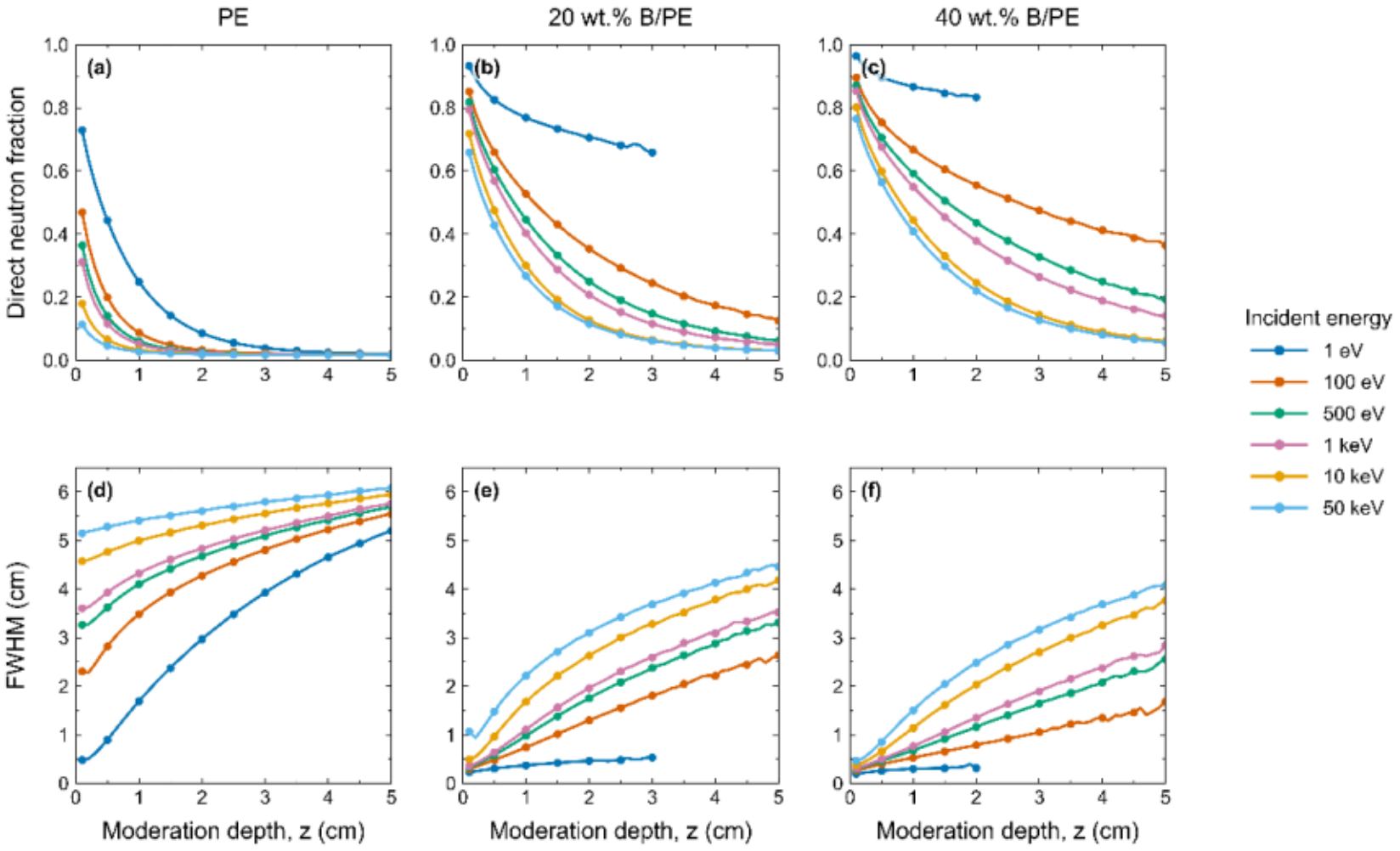

FIG. 4. (a)–(c) Fraction of uncollided neutrons at different depths of moderators; (d)–(f) FWHM of the transverse distributions of scattered neutrons.

FWHM of scattered neutrons for 10keV-range epithermal incident neutrons are around 4 cm, indicating limited spatial resolution.

In comparison, the uncollided response fraction decreases slower in borated polyethylene moderator. As shown in Figs. 4(b) and 4(c), at a moderation depth of 0.5 cm, the uncollided-neutron response fractions remain above 0.4 and 0.6 for incident neutron energies up to 50 keV in the 20 wt.% and 40 wt.% B/PE moderators, respectively. For both $B_4C$-dopted PE moderators, the fractions decrease with increasing moderation depth, but the fraction in 40 wt.% B/PE remains above 0.2 even at 3 cm. These results indicate that increasing the $B_4C$ content helps maintain a higher uncollided response fraction at greater moderation depths. Figs. 4(d) and 4(e) show that the scattered neutrons have narrower transverse FWHMs in the $B_4C$/PE moderator than in the pure PE moderator. The higher fractions and narrower FWHM values indicating a better spatial resolution with a $B_4C$/PE moderator. These results show that increasing the $B_4C$ content effectively suppresses the transverse spreading of neutrons within the moderator and improves the spatial resolution of the monitor.

Although the uncollided-neutron response fractions remain dominant at depths below 0.5 cm in the 20 wt.% and 40 wt.% B/PE moderators for incident epithermal neutrons in the 10-keV range, the optimal moderator thickness cannot be determined based solely on this criterion. Energy resolution is another key performance parameter that must be considered in the design of a BNCT beam monitor.

## B. Response functions at different moderator depths

Fig. 5 shows the calculated response functions at different depths of the three moderator materials. In the response function calculation, a planar neutron source model with dimension of $10 \times 10$ $cm^2$ was used to irradiate the front face of the moderator. The moderator geometry model is as shown in Fig. 1. The moderation depths ranged from 0.5 to 5.0 cm in 0.5 cm increments and a tally mesh with voxel size of $0.5 \times 0.5 \times 0.5$ $cm^3$ was employed.

As shown in Fig. 5(a), the response functions at different depths of PE moderator cover a wide energy range, from the thermal region to several MeV. In the 0.1 eV–1 keV energy range, detectors located at depths of up to approximately 3 cm exhibit relatively high responses with distinct peaks. At shallower depths, the peaks are located near 1 eV. Below 1 keV, the distinct response-function shapes at different depths (up to ~3 cm) indicate acceptable energy resolution. However, the similar response-function shapes observed above 1 keV indicate that a monitor based on a pure PE moderator would exhibit poor energy resolution in this energy range, making it difficult to adequately characterize the BNCT-relevant neutron spectrum, which typically peaks around 10 keV.

As shown in Figs. 5(b) and 5(c), the response functions at different depths of $B_4C$/PE moderators exhibit distinct, narrow peaks, with energy thresholds increasing with depths. Their shapes differ considerably over the range from thermal neutron energies to 1 MeV, indicating relatively high energy resolution in this range. This range covers the neutron energies in BNCT beams, indicating that a monitor based on $B_4C$/PE provides relatively high energy resolution. A moderation depth of ~5 cm corresponds to an energy threshold of around 10 keV, which falls within the dominant energy region of BNCT neutron beams. Increasing the moderation depth to 10 cm extends the energy coverage to 1 MeV, suggesting that a moderator thickness of 10 cm is sufficient to provide good energy resolution over the entire energy range relevant to BNCT neutron beams.

In this work, the neutron beam monitor is designed to incorporate a 10-cm-thick $B_4C$/PE moderator. As shown in Figs. 5(b) and 5(c), for neutrons with energies below 10 eV, only a few shallow detectors are required for neutron spectrum unfolding, owing to the distinct response-function shapes with threshold energies varying from $10^{-3}$ to 10 eV. As indicated by Figs. 4(b) and 4(c), these low-energy neutrons also exhibit uncollided-neutron response fractions exceeding 60%, suggesting good preservation of incident position information and, consequently, good spatial resolution.

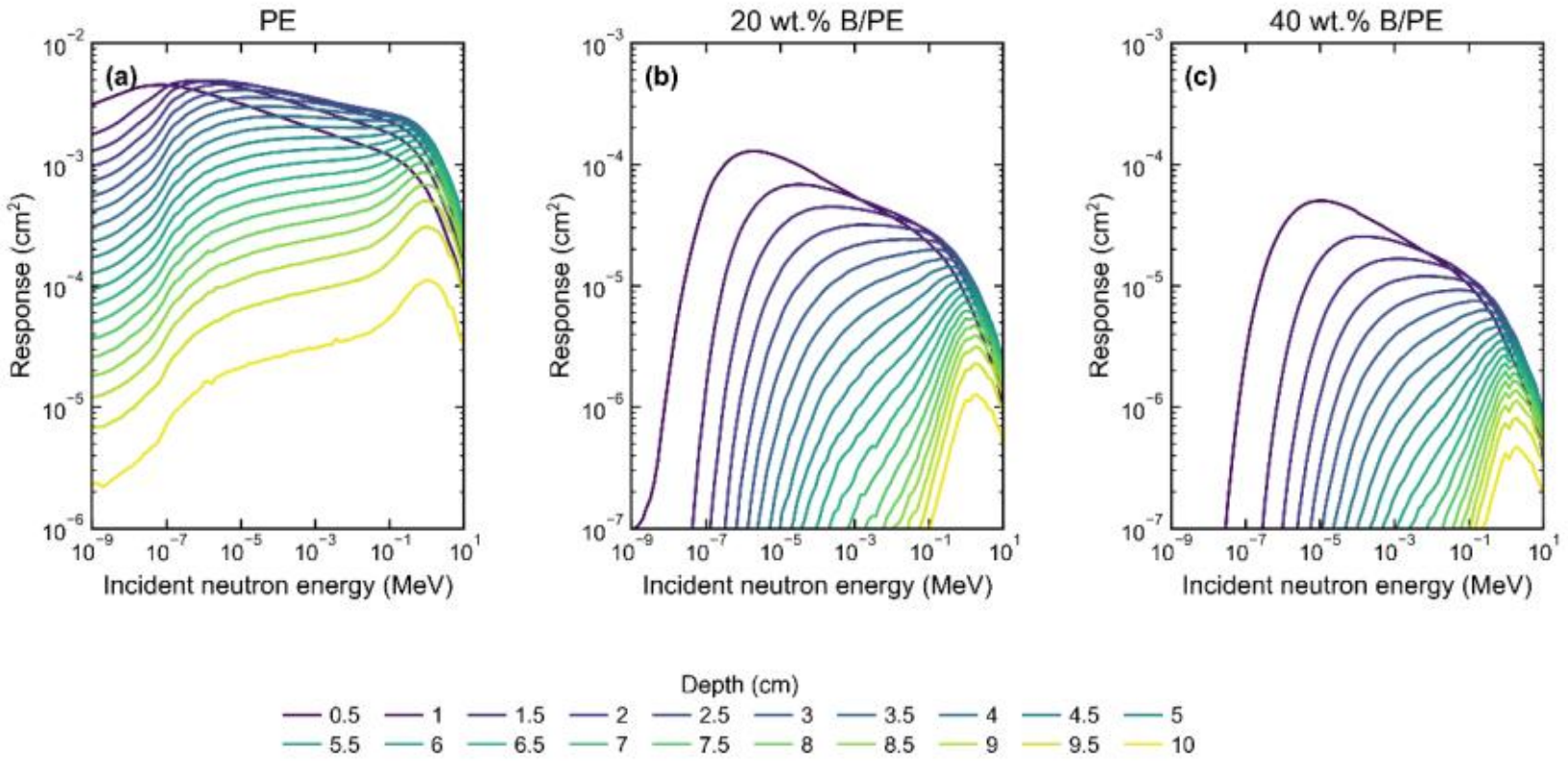

FIG. 5. Response functions for detection elements at different depths of moderators.

For neutrons in the 10-keV epithermal energy range relevant to BNCT, detector elements located within the first 5 cm of the moderator depth contribute predominantly to neutron spectrum unfolding. As shown in Figs. 4(b) and 4(c), the uncollided-neutron response fractions are below 40% at most depths, indicating that scattered neutrons make a substantial contribution to the spatial resolution. The transverse FWHM values of the scattered-neutron distributions are around 2.5 cm, as shown in Figs. 4(e -f). Taking into account the contribution of uncollided neutrons, the overall spatial resolution is estimated to be on the order of 1 cm.

Overall, a 5-cm-thick $B_4C$/PE moderator is expected to provide good energy and spatial resolution for BNCT neutron beams. Furthermore, comparisons of the results in Figs. 4 and 5 show that increasing the boron content beyond 20 wt.% does not lead to significant improvements in either energy or spatial resolution. Therefore, 20 wt.% B/PE was selected as the baseline moderator material for the subsequent monitor design.

## III. RESULTS AND DISCUSSION

### A. Weight Function

A weight function is required to establish a mathematical relationship between the energy and spatial distributions of incident neutrons and spatial distributions of detector counts within the moderator [31-35]. It represents the probability that source neutrons with different incident energies and positions are detected by a given detection element within the moderator. This provides the mathematical basis for joint reconstruction of the energy and spatial distributions of BNCT neutron beams.

The relationship between the measured counts $C(x_d,y_d,z_d)$ and the energy–spatial distribution of incident neutrons $\Phi(E,x_s,y_s)$ is given by Eq. (1) [35]:

$$\mathrm{C}(\mathrm{x_d}, \mathrm{y_d}, \mathrm{z_d}) = \iiint \mathrm{W}(\mathrm{x_d}, \mathrm{y_d}, \mathrm{z_d}; \mathrm{E}, \mathrm{x_s}, \mathrm{y_s})\Phi(\mathrm{E}, \mathrm{x_s}, \mathrm{y_s})\mathrm{dE}\mathrm{dx_s}\mathrm{dy_s}, \quad (1)$$

where, $\mathrm{W}(\mathrm{x_d}, \mathrm{y_d}, \mathrm{z_d}; \mathrm{E}, \mathrm{x_s}, \mathrm{y_s})$ is the weight function of the monitor, and $\mathrm{C}(\mathrm{x_d}, \mathrm{y_d}, \mathrm{z_d})$ denotes the counts measured by the detector element at the position ($x_d$, $y_d$, $z_d$) within the moderator. The coordinates ($x_d$, $y_d$, $z_d$) are as defined in Fig. 1. The variable E denotes the incident neutron energy, while $x_s$ and $y_s$ specify the incident position in the neutron beam profile.

To calculate the weight function, the neutron fluence of monoenergetic neutrons incident at a position of the beam profile is defined as:

$$\Phi(\mathrm{E}, \mathrm{x_s}, \mathrm{y_s}) = \Phi_\mathrm{n}\delta(\mathrm{E_0} - \mathrm{E})\delta(\mathrm{x_{s0}} - \mathrm{x_s})\delta(\mathrm{y_{s0}} - \mathrm{y_s}), \quad (2)$$

here, $\mathrm{E_0}$ denotes the incident neutron energy, while $\mathrm{x_{s0}}$ and $\mathrm{y_{s0}}$ specify the incident position on the beam profile. $\Phi_\mathrm{n}$ is the incident neutron fluence at this position, with a unit of $cm^{-2}$.

Combing Eq. (1) and (2), the weight function at $(\mathrm{E_0}, \mathrm{x_{s0}}, \mathrm{y_{s0}})$ can be given by Eq. (3):

$$\mathrm{W}(\mathrm{x_d}, \mathrm{y_d}, \mathrm{z_d}; \mathrm{E_0}, \mathrm{x_{s0}}, \mathrm{y_{s0}}) = \frac{\mathrm{C}(\mathrm{x_d}, \mathrm{y_d}, \mathrm{z_d})}{\Phi_\mathrm{n}}. \quad (3)$$

According to Eq. (3), the weight function is calculated as the ratio of the detector counts at a position ($x_d$, $y_d$, $z_d$) inside the moderator to the incident neutron fluence $\Phi_n$ at the ($E_0$, $x_{s0}$, $y_{s0}$) position of the beam profile.

For the present monitor, the detection element count $\mathrm{C}(\mathrm{x_d}, \mathrm{y_d}, \mathrm{z_d})$ can be calculated using Eq. (4):

$$\mathrm{C}(\mathrm{x_d}, \mathrm{y_d}, \mathrm{z_d}) = \int \mathrm{S_m}(\varepsilon, \mathrm{x_d}, \mathrm{y_d}, \mathrm{z_d}; \mathrm{E_0}, \mathrm{x_{s0}}, \mathrm{y_{s0}})\mathrm{R_d}(\mathrm{x_d}, \mathrm{y_d}, \mathrm{z_d}, \varepsilon)\mathrm{d}\varepsilon, \quad (4)$$

where, $S_m$ denotes the energy distribution of moderated neutron fluence at the detection position $(\mathrm{x_d}, \mathrm{y_d}, \mathrm{z_d})$, resulting from incident neutrons with an energy of $\mathrm{E_0}$, a fluence of $\Phi_\mathrm{n}$, and incident position $(\mathrm{x_{s0}}, \mathrm{y_{s0}})$, while $\varepsilon$ denotes the moderated neutron energy at the detection element position. $\mathrm{R}_d$ denotes the response function of the detection element at $(\mathrm{x_d}, \mathrm{y_d}, \mathrm{z_d})$ position. In this work, a GEM-based thermal neutron detector with a $B_4C$ converter coating on the cathode can be used to measure the spatial distribution of moderated neutrons [30]. Therefore, $\mathrm{R}_d$ is mainly determined by the total number of $_{10}B$ atoms $N_{10}$ at the detection element, $^{10}B(n, \alpha)^7Li$ reaction cross section $\sigma_{10}(\varepsilon)$, the self-shielding factor of the conversion layer $S(\varepsilon)$, the geometrical probability $G(\varepsilon)$ that the reaction products escape from the conversion layer and enter the gas-sensitive region, and the fraction $\eta$ of the counts above a given threshold of the pulse height spectrum [30,36]. $\mathrm{R_d}$ can be expressed as Eq. (5):

$$\mathrm{R_d}(\mathrm{x_d}, \mathrm{y_d}, \mathrm{z_d}, \varepsilon) = N_{10}\sigma_{10}(\varepsilon)S(\varepsilon)\,G(\varepsilon)\eta(\varepsilon). \quad (5)$$

Substituting Eq. (4) into Eq. (3) gives Eq. (6) for calculating weight functions,

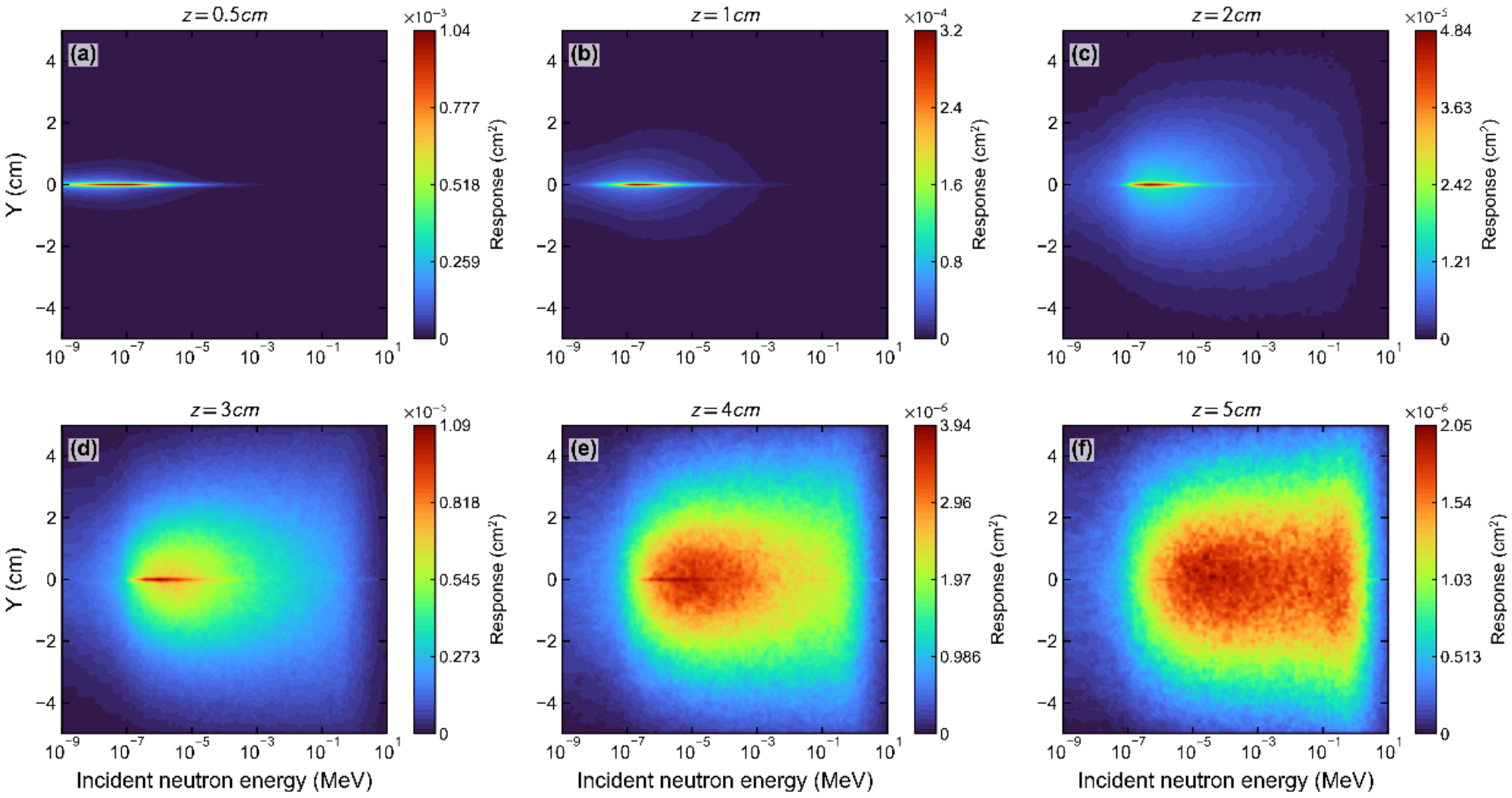

FIG. 6. Weight functions of detection elements at different depths z within the polyethylene moderator (x=y=0); the color scale is linear.

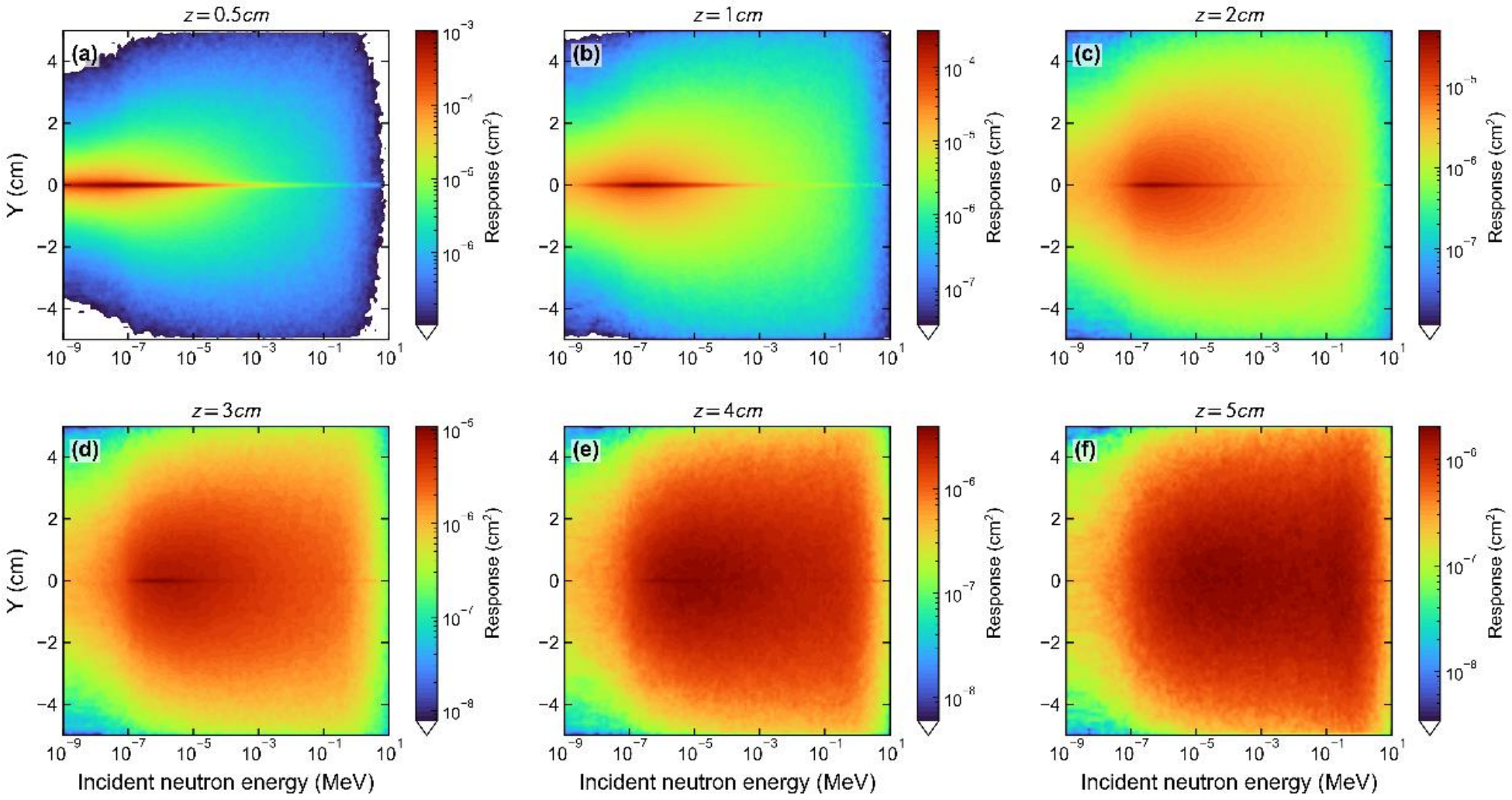

FIG. 7. Weight functions of detection elements at different depths z within the polyethylene moderator (x=y=0); the color scale is logarithmic.

$$
\begin{aligned}
&\mathrm{W}(\mathrm{x_d}, \mathrm{y_d}, \mathrm{z_d}; \mathrm{E_0}, \mathrm{x_{s0}}, \mathrm{y_{s0}}) \\
&= \frac{1}{\Phi_n} \int \mathrm{S_m}\,(\varepsilon, \mathrm{x_d}, \mathrm{y_d}, \mathrm{z_d}; \mathrm{E_0}, \mathrm{x_{s0}}, \mathrm{y_{s0}}) \mathrm{R_d}(\mathrm{x_d}, \mathrm{y_d}, \mathrm{z_d}, \varepsilon) \mathrm{d}\varepsilon. \quad (6)
\end{aligned}
$$

Figs. 6–9 show the calculated weight functions. Four detection elements at depths of $\mathrm{z_d} = 0.5, 1, 2$ and 3 cm along the z direction (x, y = 0) were selected to illustrate the weight functions at different depths. The horizontal axis represents the incident neutron energy **E** in MeV, while the vertical axis represents the transverse incident position $\mathrm{y_s}$ on the beam profile in cm.

Figs. 6 and 7 show the weight functions of detection elements at different depths in the PE moderator. The results are presented on linear and logarithmic scales. The linear scale shows the main response regions and response magnitudes, whereas the logarithmic scale shows the detailed variation of the weight function in the energy and spatial dimensions. A high-weight region indicates that neutrons with specific incident energies and positions have relatively high possibilities to be detected by the corresponding detection element. The energy and spatial distribution widths of the weight function can reflect the resolving capability of the monitor to the incident neutron energy and position, respectively.

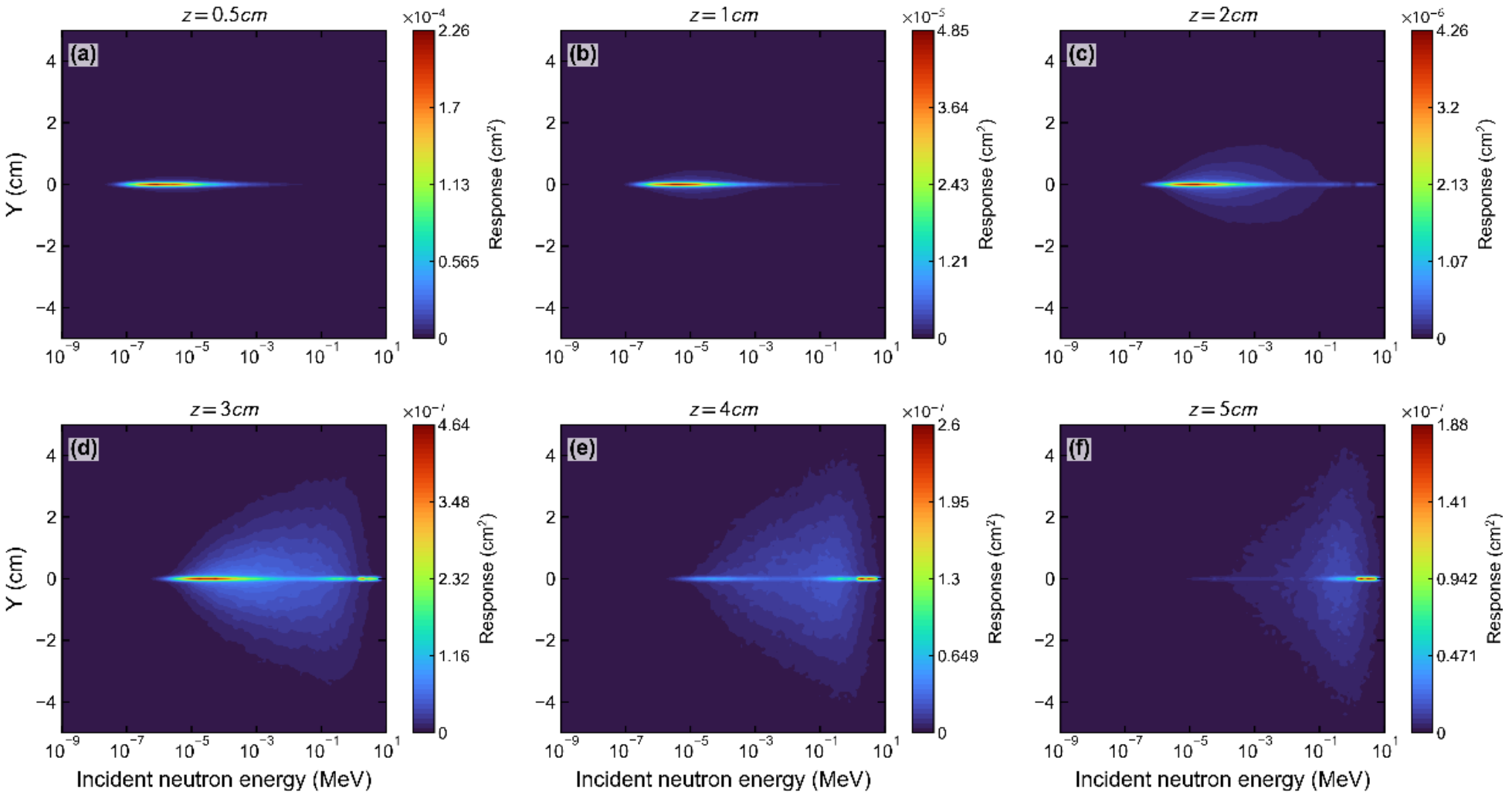

FIG. 8. Weight functions of detection elements at different depths z within the 25 wt.% $B_4C$/PE moderator (x=y=0); the color scale is linear.

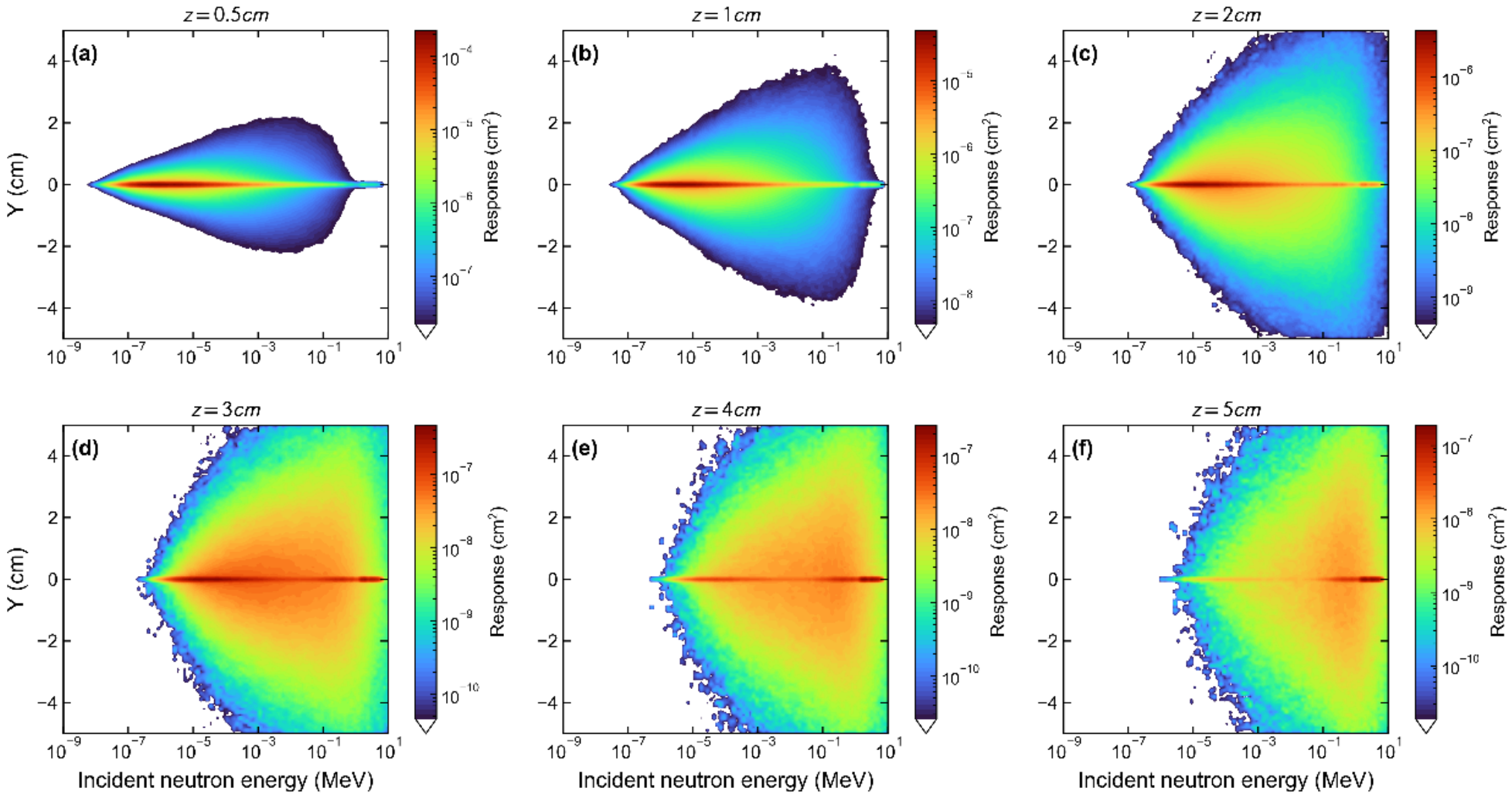

FIG. 9. Weight functions of detection elements at different depths z within the 25 wt.% B4C/PE moderator (x=y=0); the color scale is logarithmic.

As shown in Figs. 6 and 7, at depths less than 2 cm in the PE moderator, the weight function has narrow distributions with radial widths within 0~0.5 cm around the incident position in the beam profile and in the energy range of $10^{-2}$ ~ 10 eV. With increasing moderation depth, the high-weight region gradually broadens in both the spatial and energy dimensions and extends toward higher incident neutron energies. As shown in Figs. 6(e-f) and 7(e-f), the detectors at deep depths of 4 and 5 cm are sensitive to keV-range epi-thermal neutrons. However, the broad spatial and energy distributions demonstrate its bad spatial and energy resolutions when employing PE as the moderator.

As shown in Figs. 8 and 9, at depths of $z < 2$ cm in the 20 wt.% B/PE moderator, the weight functions exhibit narrow radial distributions, with widths below 0.5 cm, and narrow energy distributions for incident neutron energies below 1 keV, indicating good spatial and energy resolution in this energy range. At depths of $z > 2$ cm, the weight functions exhibit a dominant, sharply localized component with narrow radial and energy distributions, accompanied by a weaker component with broader radial and energy distributions. The dominant component covers the 10-keV-range epithermal neutrons, indicating that the monitor also provides good energy and spatial resolution in this energy range, although slightly poorer than those achieved for neutrons with energies below 1 keV. These results demonstrate that incorporating $B_4C$ into the PE moderator improves the energy and spatial discrimination capabilities of the detection elements, yielding more favorable weight functions for the joint reconstruction of the incident neutron energy and spatial distributions.

## B. Energy-spatial distribution unfolding test

When constructing the energy–spatial weight function, the continuous spatial distribution of incident neutrons needs to be discretized. The neutron beam profile can be discretized using either a two-dimensional grid or a set of concentric annular regions. Since BNCT neutron beams typically have a circular cross section, the neutron energy and spatial distributions can be assumed to be azimuthally symmetric, such that they depend only on the radial distance from the beam axis. Therefore, discretizing the beam profile into concentric annular regions can substantially reduce the number of spatial partitions.

For a realistic BNCT neutron beam with a given energy and spatial distributions, neutrons of a specific incident energy and position contribute to the detection element counts at different locations within the moderator, as measured by high-spatial-resolution detectors. For a neutron beam represented by $\mathbf{\Phi}(\mathrm{E}, \mathrm{x_s}, \mathrm{y_s})$, the detector count $\mathbf{C}(\mathrm{x_d}, \mathrm{y_d}, \mathrm{z_d})$ at a given position within the moderator is the sum of the contributions from incident neutrons across all energies and spatial positions. Therefore, the spatial distribution of detector counts within the moderator can be regarded as a superposition of the detection element responses to neutrons with different incident energies and positions.

In experiments, **C** can be measured, while the weight function **E** can be obtained in advance by calibration procedure that combines Monte Carlo simulations and experimental characterization. Therefore, the energy–spatial distribution $\mathbf{\Phi}$ can be obtained by using the least squares method. Mathematically, this is as inversion problem. As demonstrated in Section 3, different weight functions reflect the varying sensitivities of detector elements at different positions to neutrons with different incident energies and spatial positions, thereby providing the physical basis for the joint unfolding of the neutron energy and spatial distributions.

However, the weight function is often ill-conditioned, and detection element count fluctuations in the measurements and model errors may be amplified during direct inversion. Therefore, direct matrix inversion is generally unsuitable for practical unfolding, and appropriate regularization constraints are required. The unfolding problem can generally be formulated as [32,33]

$$\widehat{\Phi} = \arg\min_{\Phi}[\|\mathrm{W}\Phi - \mathrm{C}\|_2^2 + \lambda\Omega(\Phi)], \tag{7}$$

where, the first term constrains the consistency between the predicted counts corresponding to the unfolded solution and the measured counts. $\Omega(\Phi)$ denotes a constraint term used to suppress unstable solutions, while $\lambda$ controls the balance between data fitting and solution stability. The specific unfolding algorithm and form of the constraint can be selected according to the characteristics of the response matrix and the statistical conditions of the measurements. Such problems generally require regularization or other stabilization methods for a stable solution.

In joint energy–spatial unfolding, a single regularization parameter may not adequately balance the different smoothing requirements of the energy and radial distributions. Multi-parameter Tikhonov regularization uses separate parameters to adjust the two constraints independently, aiming to suppress radial fluctuations while limiting excessive smoothing of spectral peaks. The corresponding unfolding solution can be written as:

$$\widehat{\Phi} = \arg\min_{\Phi \geq 0}\left[\sum_{i=1}^{N}\frac{(W_i\Phi - C_i)}{C_i^2} + \lambda_E\|L_E\Phi\|_2^2 + \lambda_r\|L_r\Phi\|_2^2\right] \tag{8}$$

where，the $\frac{1}{C_i^2}$ is the residual weight, while $\lambda_E$ and $\lambda_r$ control the energy and radial regularization strengths, respectively. The two regularization terms were combined with the data-fitting term to form the multi-parameter Tikhonov objective function.

A simulated dataset was generated to evaluate the energy-spatial distribution unfolding performance of this proposed approach for BNCT neutron beams. The incident neutron energy range of $10^{-8}$~10 MeV was divided into 45 logarithmically spaced energy groups, with five groups per decade. The BNCT beam profile was divided into eight concentric regions with radial boundaries at $r_i = 5(i/8)^{2/3}cm$, where $i$ denotes the ring index increasing from 1 (central region) to 8 (outermost region). Within the moderator depicted in Fig. 1, 21 detection planes were defined at 5 mm intervals along the depth direction, each with a two-dimensional detection element size of 5 mm × 5 mm. Based on this discretization, a weight function matrix was constructed using Monte Carlo simulations. The matrix was then convoluted by the reference spectrum [12,37] to obtain unperturbed theoretical counts of these detection elements, ranging from approximately

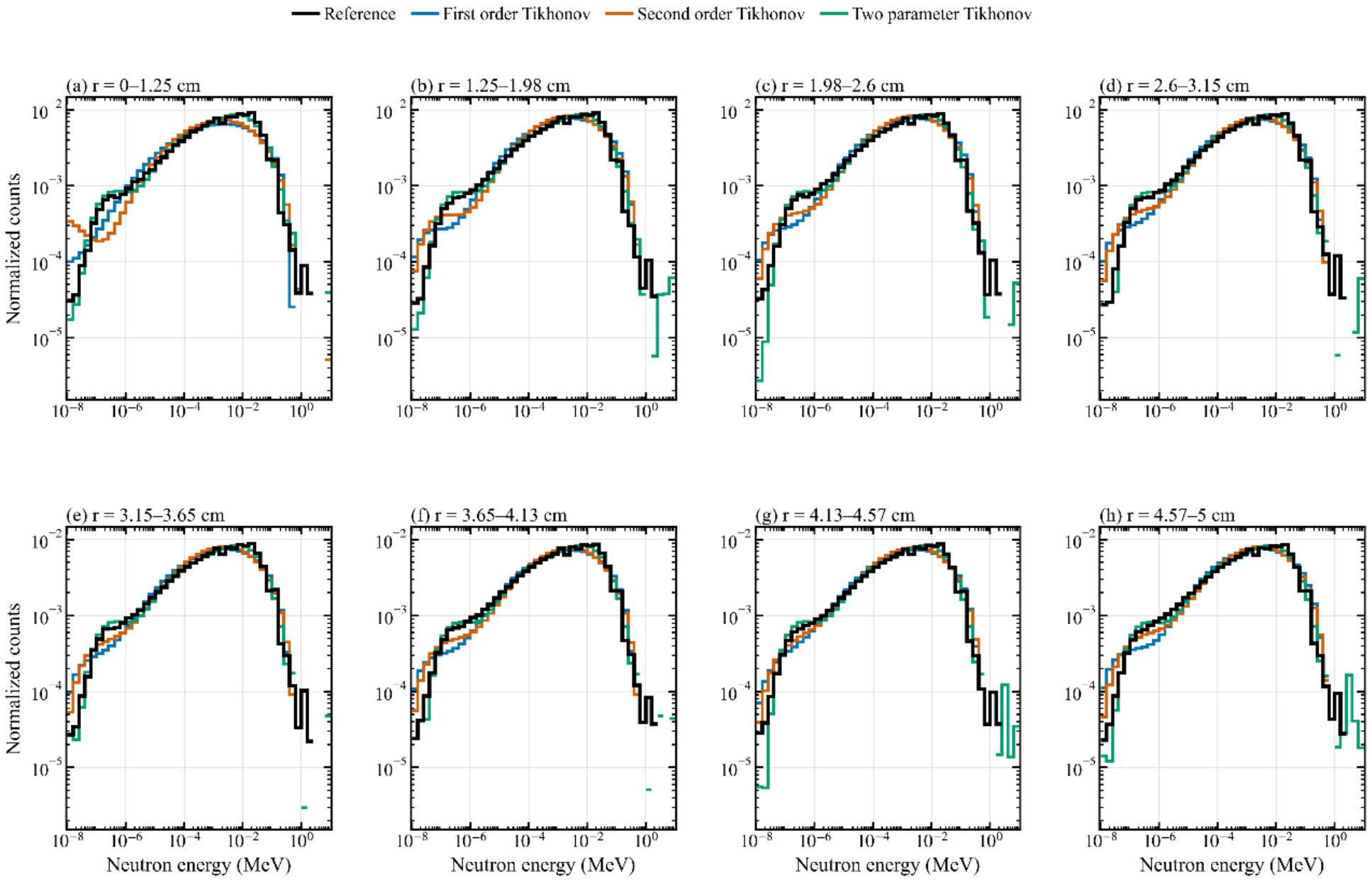

FIG. 10. unfolding results obtained using first-order, second-order, and multi-parameter Tikhonov regularization. panels a~h correspond to the eight concentric regions of the BNCT beam profile.

~$10^3$ at shallow positions to ~$10^7$ at deeper positions. To simulate random measurement uncertainties, independent Gaussian fluctuation with a standard deviation of 5% was added to each detection element counts.

In the multi-parameter Tikhonov regularization, the second-order difference regularization ($L_{\mathrm{E}}$) constrained discrete spectral curvature within each radial region, while first-order difference regularization ($L_{\mathrm{r}}$) limited fluence differences between adjacent regions within each energy group. The optimal parameters, ($\lambda_E$=0.00013) and ($\lambda_r$=0.00127), were determined using two-dimensional generalized cross-validation (GCV). As shown in Fig. 10, the multi-parameter method exhibited an average relative deviation of 20.6% in individual energy bins and a relative deviation of only 0.9% in the total fluence, both with respect to the reference values. In each concentric region, the unfolded spectral shapes agreed more closely with the reference spectra than those obtained using first- and second-order Tikhonov regularization, which employs a single regularization parameter.

## IV. CONCLUSIONS

BNCT beam characterization and even monitoring require knowledge of spatial and energy distribution of neutron beam profile. These distributions can potentially be encoded in the spatial distribution of moderated neutrons within a moderator, enabling their reconstruction with high spatial and energy resolution.

MCNP simulations were performed to compare the spatial distributions of moderated neutrons within three moderators: PE, 25 wt.% $B_4C$/PE, and 50 wt.% $B_4C$/PE. When epithermal neutrons are normally incident on a localized point on the borated polyethylene moderator surface, they produce a narrow (sub-centimeter) and elongated (several-centimeter) distribution of moderated neutrons within the moderator, suggesting centimeter-level spatial resolution. Besides, the depth distribution of the moderated neutrons contains the energy spectrum information. For detection elements at different depths, the narrow response functions with thresholds in the epi-thermal region demonstrate the excellent energy resolution to epithermal neutrons for this suggested approach.

The weight function was then suggested to relate the energy–spatial distribution of incident neutrons to the counts of these detection elements within the moderator. Joint unfolding was formulated as a regularized inverse problem based on the weight function matrix, providing a mathematical basis for reconstructing the energy and spatial distributions of BNCT neutron beams. A multi-parameter Tikhonov regularization method was developed in preliminary reconstructions. The beam profile is divided into eight concentric regions with radial boundaries located at 1.25, 1.98, 2.60, 3.15, 3.65, 4.13, 4.57, and 5.00 cm, respectively. With 21 detection planes spaced at 5 mm intervals and a spatial sampling size of 5 mm × 5 mm, the spectra unfolded and averaged over the eight regions exhibited an average relative fluence deviation of 20.6% across individual energy bins, while the relative deviation in the total fluence was only 0.9%. These results preliminarily demonstrate the sub-centimeter spatial resolution and excellent spectrum unfolding capability.

In the future, semiconductor-based thermal neutron detectors could enable sub-centimeter-resolution measurements of the moderated neutrons within the borated polyethylene moderator [25,36,38,39], facilitating online neutron beam characterization and monitoring. As an initial proof-of-principle demonstration, the proposed approach will first be implemented using in-house high-spatial-resolution, large-area planar thermal neutron detectors, such as GEM detectors [30,40-42] and activation foils coupled with imaging plates [20,21]. The work will focus on developing reconstruction algorithms and evaluating reconstruction accuracy under realistic BNCT neutron beam conditions.

## ACKNOWLEDGMENTS

This work was supported in part by the National Natural Science Foundation of China under Grant 12375297 and Grant 12105144, in part by the International Research Cooperation Project of Jiangsu Province under Grant BZ2024018, in part by the Fundamental Research Funds for the Central Universities under Grant NC2026026.